\documentclass[aps,prb,twocolumn,superscriptaddress,floatfix]{revtex4-2}
\usepackage{verbatim}
\usepackage[T1]{fontenc}
\usepackage[utf8]{inputenc}
\usepackage{amsmath,amssymb,mathtools,amsthm}
\usepackage{graphicx}
\usepackage{braket}
\usepackage{bm}
\usepackage{CJK}
\usepackage[colorlinks,linkcolor=blue,anchorcolor=blue, citecolor=blue,urlcolor=blue,]{hyperref}
\usepackage{float}
\usepackage{ragged2e}
\usepackage{enumitem}

\newtheorem{theorem}{Theorem}
\newtheorem*{theorem*}{Theorem}

\newif\ifrev\revfalse
\newcommand{\rev}[1]{\ifrev{\color{blue}#1}\else#1\fi}

\begin{document}
\begin{CJK*}{UTF8}{bsmi}

\title{Numerical Approaches to Canonical Transformations in the Second-Quantized Representation}

\author{Zhiyu Fan (\CJKfamily{gbsn}樊知宇)}
\affiliation{School of Physics and Astronomy, Shanghai Jiao Tong University, Shanghai 200240, China}

\author{Matheus de Sousa}
\affiliation{School of Physics and Astronomy, Shanghai Jiao Tong University, Shanghai 200240, China}

\author{Wei Ku (\CJKfamily{bsmi}顧威)}
\email{weiku@sjtu.edu.cn}
\affiliation{School of Physics and Astronomy, Shanghai Jiao Tong University, Shanghai 200240, China}
\affiliation{Key Laboratory of Artificial Structures and Quantum Control (Ministry of Education), Shanghai 200240, China} 
\affiliation{Shanghai Branch, Hefei National Laboratory, Shanghai 201315, People's Republic of China}

\begin{abstract}
Canonical transformations from a second-quantized representation of bare particles to one of dressed particles provide a powerful tool for describing emergent many-body dynamics.
Yet, the use of such a generic tool has been mostly limited to analytical studies in perturbative regimes.
After reviewing the basic structure and several useful properties of these transformations, we present a numerical approach based on symbolic manipulation.
We then introduce a more efficient algorithm that achieves the same transformation using standard matrix operations.
Along the way, we impose maximal similarity as a constraint to ensure a meaningful physical interpretation.
Finally, we illustrate several applications through representative examples, including a systematic derivation of effective Hamiltonians for bilayer nickelates and a two-body renormalization-group flow analysis of the Hubbard model. 
\end{abstract}

\maketitle
\end{CJK*}

\section{Tracking emergent dynamics}
\label{sec:introduction}
Efficiently organizing the complete quantum information of an $N$-particle system is a central challenge in quantum many-body physics.
Traditionally, exact diagonalization~\cite{DagottoCorrelated1994,HaldaneRezayi1985,LinExact1993} in a convenient orthonormal basis of ``bare'' states has served as the standard approach because an eigen-representation provides the most efficient linear-algebraic description.
One can then evaluate experimentally accessible observables of the bare particles, including various dynamical correlation functions.

Despite its apparent efficiency in organizing the complete $N$-body information, this approach has a clear limitation regarding the physical relevance of the resulting information.
One must first hypothesize the essential physics and then evaluate the corresponding correlation functions to assess the relevance of that hypothesis.
Consequently, when a system is governed by an unusual correlation, such as a three-body spin-charge correlation, this trial-and-error procedure does not automatically reveal the essential physics.
Furthermore, the modern understanding of correlated systems~\cite{ImadaMetal1998,keimerPhysics2017} has revealed a rich evolution of emergent dynamics across the spacetime scales probed by different experiments.
A systematic tool that automatically tracks this evolution is therefore needed.

The canonical transformation (CT)~\cite{schriefferRelation1966, harrisSingleParticle1967,frohlichElectrons1954} has been recognized as a useful analytical tool for addressing this challenge.
It is best known for deriving effective Hamiltonians from high-energy Hamiltonians; for example, Harris and Lange~\cite{harrisSingleParticle1967} were the first to use a CT to derive the $t$-$J$ model from the Hubbard model.
Later, Wegner~\cite{wegnerFlowequations1994} and Glazek and Wilson~\cite{glazekRenormalization1993} generalized this technique into the form of differential equations, \rev{commonly referred to as ``flow equation''\,\cite{kehreinFlow2006}}, which systematically remove (almost) all couplings.
Within their method, couplings that involve large energy fluctuations tend to be suppressed faster. 

Within the CT framework, numerical advances have been made by White~\cite{whiteNumerical2002} and by Chan and co-workers~\cite{neuscammanReview2010} in the quantum-chemistry context. 
These studies have leveraged the advantages of CT to some extent, yet its unique way of organizing many-body dynamics and information remains undervalued, since these studies focus mostly on the ground state rather than on the slow dynamics.
\rev{Over the last few decades, the flow equation has also been widely employed in the field of many-body localization (MBL), particularly in integrable systems~\cite{serbynLocal2013,  husePhenomenology2014, monthusManybody2016, rademakerExplicit2016, imbrieLocal2017, deroeckManybody2017, rademakerManybodyLocalizationPerspective2017,  thomsonDynamicsDisorderedQuantum2020, RossoDiss2020, herreInvestigating2025}.
To facilitate the algebraic operations, tensor-network~\cite{Serkan2016EntanglementCU, HamiltonQuant2023,LiuCon2026} and tensor-flow~\cite{thomsonLocal2023,thomsonUnravelling2024} have been developed in these studies.
}

Here, we propose that the long-established but still under-appreciated numerical canonical transformation (NCT) in the second-quantized representation~\cite{whiteNumerical2002} offers an ideal solution to this general problem of emergent slow dynamics.
\rev{Consider a system described by a \textit{number-conserving} Hamiltonian, $H[c_i]$, as a functional of bare particles, $c_i$,}
\begin{align}
H=\sum_{ij}t_{ij}c_{i}^{\dagger}c_{j}&+\sum_{ijkl}v^{(2)}_{ij;kl}c_{i}^{\dagger}c_{j}^{\dagger}c_{l}c_{k} \nonumber \\
&+\rev{\sum_{ijklmn}}v^{(3)}_{ijk;lmn}c_{i}^{\dagger}c_{j}^{\dagger}c_{k}^\dagger c_{n}c_{m}c_{l}+\cdots,
\label{eq:ab-initio}
\end{align}
\rev{
with fully antisymmetrized (fermions) or symmetrized (bosons) coefficients.}
By applying a canonical transformation via a unitary operator $U$ to the second-quantized \rev{basis} operators $c_i$,
\begin{equation} 
\tilde{c}_{i}=U^{\dagger}c_{i}U,
\label{eq:ct} 
\end{equation}
the \textit{dressed} particles $\tilde{c}_i$ absorb the less relevant (faster) dynamics into their internal structure, leaving only their slower external dynamics in the Hamiltonian,
\begin{equation}
    \tilde{H}[\tilde{c}_i]\equiv H[c_i]=H[U\tilde{c}_iU^{\dagger}]=UH[\tilde{c}_i]U^{\dagger}, \label{eq:H_ct}
\end{equation}
\rev{
when represented as a functional of the dressed particles, $\tilde{c}_i$.
Note that the physical Hamiltonian (originally represented as a functional, $H[c_i]$, of bare particles $c_i$) remains the same in Eq.~\ref{eq:H_ct}, but only \textit{appears} differently as $\tilde{H}[\tilde{c}_i]$, when represented via dressed particles, $\tilde{c}_i$.}
A systematic application of this transformation can therefore identify the relevant dressed objects and their slow dynamics at a chosen spacetime scale.

This article briefly reviews the general structure and useful properties of canonical transformations in the second-quantized representation.
We then present a direct numerical implementation based on symbolic manipulation, followed by a more efficient implementation based on matrix manipulation.
Alongside the numerical procedure, we discuss the need for an optimal gauge choice and how to implement it to achieve a physically desired representation with minimal fluctuations.
Next, we discuss several systematic applications of the transformation.
Finally, we demonstrate these methods via a few representative examples.

\section{Some general properties of canonical transformations}
\label{sec:properties-of-ct}
The most common way to conduct a unitary transformation is through the Baker--Campbell--Hausdorff formula
\begin{align}
    \tilde{c}=e^{-A}ce^{A}=c+[c,A]+\frac{1}{2!}[[c,A],A]+\cdots,
\label{eq:bch_1}
\end{align}
and
\begin{align}
    \tilde{H}=e^{A}He^{-A} = H+[A,H]+\frac{1}{2!}[A,[A,H]]+\cdots
\label{eq:bch}
\end{align} 
\rev{through the generator, $A\equiv \log(U)$, of the unitary transformation.}
This formula is particularly useful in practice when the transformation is performed by a series of ``weak'' transformations, $U=\dots U_3U_2U_1$ with each $U_n\sim 1$.
In that case, $A$ is chosen straightforwardly as a collection of the undesired off-diagonal elements.

Performing the transformations in both Eqs.~\ref{eq:bch_1} and~\ref{eq:bch} requires an efficient way to convert between $U[\tilde{c}_i]$ and $U[c_i]$, which benefits from the unitarity of the canonical transformations:
\rev{
\begin{theorem}
    \label{them:one}
    \begin{equation}
    \tilde{U}[\tilde{c}]\equiv U[c] = U[U[\tilde{c}]\tilde{c}U^\dagger[\tilde{c}]] = U[\tilde{c}]U[\tilde{c}]U^\dagger[\tilde{c}]=U[\tilde{c}].
\end{equation}
\end{theorem}
\noindent That is, the unitary operator, $U$, has a unique property that it has \textit{identical} functional form when represented in $c$ and $\tilde{c}$, even though $\tilde{c}\neq c$.
Accordingly, its generator has the same property, $\tilde{A}[\tilde{c}]=A[\tilde{c}]$.
}

An advantage of using the second-quantized formulation is its ability to identify an $n$-particle dynamical process as an $n$-body operator \rev{(defined as an $n$-body \textit{normal-ordered} operator that is inactive for systems with particle number less than $n$).}
Once such emergent behavior has been identified, it can automatically be applied to any system with particle number $N\geq n$.
This observation comes from the fact that, in general, any commutator obeys the following constraint:
\begin{theorem}
    \rev{The commutation between an $n_1$-body operator and an $n_2$-body operator generates only $n$-body operators with $n\in[\max\{n_1,n_2\},\,n_1+n_2-1]$.}
    \label{them:two}
\end{theorem}
\noindent This constraint has two implications for the canonically transformed Hamiltonians.
First, the lower bound of this result implies that any $n$-body diagonalization procedure, which \rev{contains only $n$-body (and higher-order)} terms in $A$, cannot modify the coefficients of \rev{lower-order} terms.
For example, \rev{one-body} coefficients cannot be modified by subsequent diagonalizations \rev{of two- through $N$-body operators}; they therefore always describe the free-particle dispersion.
As a result, it is sufficient to obtain all \rev{$n$-body} coefficients in the eigen-representation within the $n$-particle Hilbert space.
In other words, the coefficients at each \rev{$n$-body order} encode intrinsic dynamical information specific to the corresponding $n$-body physics, in contrast to the common view in effective field theories, in which many-body information has been traced out, leaving only few-body effective dynamics.

The canonically transformed Hamiltonian exhibits an additional \rev{order-by-order} trace conservation as a natural extension of the usual matrix trace conservation under a unitary transformation.
\rev{
\begin{theorem}
     The unrestricted diagonal trace at each $n$-body order, $\sum_{i}t_{ii}$, $\sum_{ij}v^{(2)}_{ij;ij}$, $\sum_{ijk}v^{(3)}_{ijk;ijk}$, \dots, is invariant under canonical transformations.
    \label{them:three}
\end{theorem}
}
\noindent The proof is based on three observations. 
(1) As implied by Theorem~\ref{them:two}, \rev{$n$-body} coefficients are fixed in an $n$-particle Hilbert space.
(2) The trace of an $n$-particle system is a conserved quantity because the canonical transformation is unitary.
\rev{
(3) For a one-body space of dimension $M$, the trace of an $n$-particle system is a fixed linear combination of the $m$-body traces ($m=1,\dots,n$) with strictly positive, statistics-dependent combinatorial weights $c_{M,n,m}\,m!$ (derived in Appendix A).
} 
Starting with the one-particle Hilbert space, we note that no \rev{lower-order} operator exists, so the \rev{one-body} trace is the same as the trace in that Hilbert space.
Its invariance under canonical transformations therefore follows.
This logic can then be applied to a two-particle system, which, with the help of \rev{one-body} invariance, leads to \rev{two-body} trace invariance, and eventually this hierarchy extends to \rev{$N$-body order}.

\section{Numerical canonical transformations}
\subsection{Symbolic manipulation}
Here, we first present a numerical procedure via direct \textit{symbolic} manipulation based on a \textit{sparse} data structure.
To this end, one must define an abstract operator space.
We begin by constructing a general one-particle index class and then specify each second-quantized operator using two ordered vectors, one for creation operators and the other for annihilation operators.
A unique ordering within each vector prevents double counting.
Each operator string is then used as a key in a standard container, such as \texttt{std::map} from the C++ standard library, and is associated with a modifiable complex coefficient.

Given a suitable operator basis, the next step is to implement commutation according to the underlying algebra.
Since the many-body operators in our data structure are naturally normal ordered, we have developed two algorithms, one for fermions and one for bosons, that automatically produce normal-ordered results after evaluating the commutators.
Consider a commutator of two normal-ordered operator strings,
\begin{equation}
\left[\prod_{i}c_{i}^{\dagger}\prod_{j}c_{j},\prod_{k}c_{k}^{\dagger}\prod_{l}c_{l}\right],
\label{eq:genric-comm}
\end{equation}
which can be separated into four parts by the general commutator decomposition rule.
The nontrivial contribution responsible for lowering the \rev{operator order} arises from the commutation between a pure creation string and a pure annihilation string; we therefore focus on this contribution.
First rearrange it into the form,
\begin{align}
\left[\prod_{i}c_{i}^{\dagger}, \prod_{j}c_{j}\right] &= s\left[\prod_{i\in C^\dagger}c_{i}^{\dagger}\cdot \prod_{i\in D^\prime}c_{i}^{\dagger}, \prod_{j\in D}c_{j}\cdot \prod_{j\in C}c_{j}\right] \nonumber \\
&\equiv s[e^{\dagger}n^{\dagger},n'e],
\label{eq:ca_decompos}
\end{align}
\rev{where $C$ and $C^\dagger$ denote, respectively, the sets (with opposite ordering) of common $j$ and $i$ indices, $D$ and $D^\prime$ the remaining indices of $j$ and $i$, and $s$ the possible minus sign resulting from an odd number of permutations of fermionic operators.
}
Because the canonical commutation relations for fermions and bosons are qualitatively different, a distinct algorithm is required for each case.

\subsubsection{Fermions}
For fermionic operators, there are essentially two possible situations: the common set contains either an even or an odd number of indices.
As a result, one can find the following relationship for the target commutator~\cite{XinPrivate2023}:
\begin{widetext}
\begin{subequations}
\begin{align}
&\left[\prod_{i=1}^{N_e}c_{i}^{\dagger},\prod_{i=1}^{N_e}c_{i}\right]=O_{N_e}^{0}+O_{N_e}^{1}\sum_{i_{1}}c_{i_{1}}^{\dagger}c_{i_{1}}+O_{N_e}^{2}\sum_{\rev{i_{1}<i_{2}}}c_{i_{1}}^{\dagger}c_{i_{2}}^{\dagger}c_{i_{2}}c_{i_{1}}+\cdots+2\times O_{N_e}^{N_e}\sum_{\rev{i_{1} <\cdots <i_{N_e}}}c_{i_{1}}^{\dagger}\cdots c_{i_{N_e}}^{\dagger}c_{i_{N_e}}\cdots c_{i_{1}},\quad N_e\ \text{odd};
\label{eq:fermion-dc-equal-odd}\\
&\left[\prod_{i=1}^{N_e}c_{i}^{\dagger},\prod_{i=1}^{N_e}c_{i}\right]=E_{N_e}^{0}+E_{N_e}^{1}\sum_{i_{1}}c_{i_{1}}^{\dagger}c_{i_{1}}+E_{N_e}^{2}\sum_{\rev{i_{1}<i_{2}}}c_{i_{1}}^{\dagger}c_{i_{2}}^{\dagger}c_{i_{2}}c_{i_{1}}+\cdots+E_{N_e}^{N_e-1}\sum_{\rev{i_{1} <\cdots <i_{N_e-1}}}c_{i_{1}}^{\dagger}\cdots c_{i_{N_e-1}}^{\dagger}c_{i_{N_e-1}}\cdots c_{i_{1}},\quad N_e\ \text{even}.
\label{eq:fermion-dc-equal-even}
\end{align}
\end{subequations}
\end{widetext}
Here, $N_e$ is the number of repeated indices; $O_{N_e}^{n}=(-1)^{\frac{N_e+2n+1}{2}}$ applies to the odd case, and $E_{N_e}^{n}=(-1)^{\frac{N_e+2n+2}{2}}$ to the even case.

\subsubsection{Bosons}
Here, we switch from $c$ to $a$ to indicate the bosonic nature of the underlying operators.
The main difference for bosonic operators is that each index can appear more than once.
Then, $[e^\dagger, e]$ can be written as follows:
\begin{align}
    [e^\dagger, e] =& \left[\prod_{i=1}^{N_e} (a_i^\dagger)^{m_i},\prod_{i=1}^{N_e}a_i^{n_i}\right] \nonumber \\
    =& \prod_{i=1}^{N_e}(a_i^\dagger)^{m_i}a_i^{n_i}-\prod_{i=1}^{N_e} a_i^{n_i}(a_i^\dagger)^{m_i},
\end{align}
where $N_e$ has the same definition as in the fermionic case. 
The second equality follows from the fact that different modes commute with each other. 
To normal-order the result, we find the following identity helpful:
\begin{equation}
a_{i}^{n}(a_{i}^{\dagger})^{m}=
\sum_{l=0}^{\min\{m,n\}}l!\binom{m}{l}\binom{n}{l}(a_{i}^{\dagger})^{m-l}a_{i}^{n-l}.
\label{eq:boson-normal-order}
\end{equation}
Applying Eq.~\ref{eq:boson-normal-order} to the second part of the commutator eventually gives
\begin{align}
\left[e^\dagger,e\right]= -\sum_{\bm l \ne \bm 0} \prod_{i=1}^{N_e} w_i(a_{i}^{\dagger})^{m_i-l_i}a_{i}^{n_i-l_i},
\label{eq:boson-dc-equal}
\end{align}
where $\bm{l}$ is a vector with $N_e$ components $l_i$, satisfying $l_i\leq \min\{m_i,n_i\}$, and $w_i\equiv l_i!\binom{m_i}{l_i}\binom{n_i}{l_i}$.
Once $[e^\dagger,e]$ has been evaluated, the other contributions only involve a straightforward ordering within each vector.
A complete description of the commutation algorithm is given in Appendix B.
With Eqs.~\ref{eq:fermion-dc-equal-odd}, \ref{eq:fermion-dc-equal-even}, and \ref{eq:boson-dc-equal}, NCT is readily applied to all quantum many-body systems.

In practice, to remove a term, \textit{e.g.}, \rev{$a^\dagger_1 a^\dagger_2 a_4 a_3$, and its Hermitian conjugate}, the generator must contain the following terms:
\begin{equation}
    A = \theta (a^\dagger_1 a^\dagger_2 a_4 a_3 - \mathrm{h.c.}),
\end{equation}
and $\theta$ can be chosen following Jacobi's prescription
\begin{equation}
    \theta = \frac{1}{2}\tan^{-1}\left(\frac{2V_{12;34}}{E_{12}-E_{34}}\right).
    \label{eq:Jacobi-choice}
\end{equation}
\rev{Here the coefficients are the matrix elements defined in the Hilbert space containing minimum required number of particles; in this case, the two-particle Hilbert space suffices.}
Note, however, that, owing to interference, the targeted term is not completely removed by this choice.
In a general setting, multiple rotations are therefore necessary.

\subsection{Efficient matrix manipulation}
\label{sec:matrix}
\rev{
Computation-wise, even with tensor formulations\,\cite{thomsonLocal2023}, symbolic manipulations are generally not as thoroughly optimized as the hardware-tuned matrix-vector operations in linear algebra libraries, such as BLAS\,\cite{ enwiki:1388537173}, LAPACK\,\cite{enwiki:1388536928}, or MKL\,\cite{enwiki:1388561946}.}
Furthermore, as the representation approaches a diagonal form, the data become intrinsically dense, thereby negating the benefits of a sparse data structure.
\rev{Here, we present a numerical approach based on standard numerical manipulation of \textit{first}-quantized matrices, which utilizes fixed dimensions, and is generally more efficient than symbolic manipulation.}

\rev{
This procedure utilizes Theorem~\ref{them:two}, which allows diagonalization of the $n$-body terms of a second-quantized Hamiltonian whose $(n-1)$-body and lower-order terms are already diagonal by diagonalizing the first-quantized Hamiltonian matrix in the complete $n$-particle Hilbert space.
Specifically, given the commutation-based canonical transformation in matrix form,
\begin{align}
    \tilde{\mathbf{H}}=&\mathbf{U}\mathbf{H}\mathbf{U}^\dagger=e^{\mathbf{A}}\mathbf{H}e^{-\mathbf{A}} \nonumber \\
    =&\mathbf{H}+[\mathbf{A},\mathbf{H}]+\frac{1}{2!}[\mathbf{A},[\mathbf{A},\mathbf{H}]]+\cdots,
\label{eq:bch_mat}
\end{align}
whose generator matrix $\mathbf{A}$ shares the exact commutation algebra of its second-quantized counterpart $A$ in Eq.~\ref{eq:bch}, the second-quantized generator $A$ simply takes the elements of $\mathbf{A}$ as its coefficients.
One can thus bring the second-quantized Hamiltonian to diagonal form systematically from one-body terms up to the desired $N$-body order.

Let $H_d^{(m)}$ denote the second-quantized Hamiltonian whose one- through $m$-body terms have been diagonalized in the representation of the $m$-body dressed particles $\tilde{c}_i^{(m)}$ (with $\tilde{c}_i^{(0)} \equiv c_i$ denoting the bare particles).
Let $\mathbf{H}_n^{(m)}$ denote its first-quantized matrix representation in the complete $n$-particle product basis $\ket{I_n^{(m)}} \equiv \prod_{i\in I_n}\tilde{c}_i^{(m)\dagger}\ket{0}$ (normalized for bosons).
Starting at $n=1$ with the bare one-particle matrix $(\mathbf{H}_1^{(0)})_{IJ} = \bra{I_1^{(0)}} H \ket{J_1^{(0)}}$, the procedure advances recursively order by order ($n = 1, 2, \dots$) as follows:

\begin{enumerate}[wide=0pt]
\item \textit{Diagonalize the $n$-th order} ---
In the complete $n$-particle Hilbert space $\{\ket{I_n^{(n-1)}}\}$, find the unitary matrix $\mathbf{U}_n$ that diagonalizes $\mathbf{H}_n^{(n-1)}$ into $\mathbf{H}_n^{(n)} = \mathbf{U}_n \mathbf{H}_n^{(n-1)} \mathbf{U}_n^{\dagger}$ (starting at $n=1$ by diagonalizing $\mathbf{H}_1^{(0)}$ to obtain $\mathbf{U}_1$).
This unitary matrix is obtained either by exact diagonalization or by a sequence of finite-step rotations generated by $\mathbf{A}_{n,r}$:
\begin{equation}
    \mathbf{U}_n \equiv \cdots e^{\mathbf{A}_{n,3}} e^{\mathbf{A}_{n,2}} e^{\mathbf{A}_{n,1}}.
    \label{eq:U_product}
\end{equation}

\item \textit{Extract the matrix generator} ---
Let $\mathbf{v}_n$ be the matrix whose columns are the right eigenvectors of $\mathbf{U}_n$ and $\mathbf{D}_n$ be the diagonal matrix of its eigenvalues, such that $\mathbf{U}_n = \mathbf{v}_n \mathbf{D}_n \mathbf{v}_n^{-1}$.
The overall $n$-body matrix generator is obtained by taking the matrix logarithm,
\begin{equation}
    \mathbf{A}_n = \log \mathbf{U}_n = \mathbf{v}_n \log(\mathbf{D}_n) \mathbf{v}_n^{-1},
    \label{eq:A_matrix}
\end{equation}
using the principal branch of the complex logarithm, which yields a stable generator for all calculations presented here.

\item \textit{Construct the second-quantized generator} ---
The corresponding second-quantized $n$-body generator is reconstructed directly in the current dressed-particle basis $\tilde{c}_i^{(n-1)}$ as
\begin{equation}
    A_n = \sum_{I J} (\mathbf{A}_n)_{I J}\left(\prod_{i\in I}\tilde{c}_{i}^{(n-1)\dagger}\right)\left(\prod_{j\in J}\tilde{c}_{j}^{(n-1)\dagger}\right)^{\dagger},
    \label{eq:A_operator}
\end{equation}
where $I$ and $J$ label the ordered $n$-particle basis states (by Theorem~\ref{them:one}, $A_n$ has the same functional form in $\tilde{c}_i^{(n-1)}$ and $\tilde{c}_i^{(n)}$).
In this way, repeated algebraic commutations are replaced by hardware-optimized matrix diagonalization in the $n$-particle Hilbert space, while retaining the second-quantized representation of the transformation.

\item \textit{Obtain the $n$-body diagonal representation} ---
At each order $n$, the irreducible diagonal $n$-body coefficients are read directly from the diagonal entries of $\mathbf{H}_n^{(n)}$ after removing the already fixed lower-order contributions.
Using the ordered operator convention of Sec.~III.A---in which each unique diagonal term such as $\tilde{c}_1^{(3)\dagger}\tilde{c}_2^{(3)\dagger}\tilde{c}_3^{(3)\dagger}\tilde{c}_3^{(3)}\tilde{c}_2^{(3)}\tilde{c}_1^{(3)}$ appears only once (absorbing the permutation multiplicity of the unrestricted sum in Eq.~\ref{eq:ab-initio})---a three-body diagonal coefficient $\tilde{v}^{(3)}_{123;123}$ is obtained from $\mathbf{H}_m^{(m)}$ ($m \le 3$) via
\begin{equation*}
    \tilde{v}^{(3)}_{123;123}
    = (\mathbf{H}_3^{(3)})_{123,123}
    - \sum_{i<j}(\mathbf{H}_2^{(2)})_{ij,ij}
    + \sum_{i=1}^{3}(\mathbf{H}_1^{(1)})_{i,i},
\end{equation*}
where the middle sum runs over the three unique pairs $\{12,13,23\}$.
Meanwhile, the sequence of second-quantized generators $\{A_1, A_2, \dots, A_n\}$ enables exact reconstruction of the dressed particles $\tilde{c}_i^{(n)}$ via Eq.~\ref{eq:bch_1}.

\item \textit{Advance to the next order} ---
Rather than applying $A_n$ algebraically to Eq.~\ref{eq:ab-initio} via Eq.~\ref{eq:bch}, we stay in the matrix representation to construct the starting matrix $\mathbf{H}_{n+1}^{(n)}$ for Step~1 of order $n+1$:
\begin{equation}
    \mathbf{H}_{n+1}^{(n)} = \mathbf{L}_{n+1}\mathbf{H}_{n+1}^{(0)}\mathbf{L}_{n+1}^{\dagger},
    \label{eq:Hnp1_rot}
\end{equation}
where $\mathbf{L}_{n+1} = \mathbf{U}_{n+1}^{(n)}\cdots\mathbf{U}_{n+1}^{(2)}\mathbf{U}_{n+1}^{(1)}$ (so that $\mathbf{L}_{n+1}^{\dagger} = \mathbf{U}_{n+1}^{(1)\dagger}\mathbf{U}_{n+1}^{(2)\dagger}\cdots\mathbf{U}_{n+1}^{(n)\dagger}$) is built from the lifted unitary matrices $\mathbf{U}_{n+1}^{(m)} = \exp(\mathbf{A}_{n+1}^{(m)})$ for $m = 1, \dots, n$.
Here, $\mathbf{A}_{n+1}^{(m)}$ is the matrix representation of the previously obtained generator $A_m$ in the $(n+1)$-particle product basis of the $(m-1)$-body dressed particles,
\begin{equation}
    (\mathbf{A}_{n+1}^{(m)})_{IJ} = \bra{I_{n+1}^{(m-1)}} A_m \ket{J_{n+1}^{(m-1)}},
    \label{eq:Aj_lift}
\end{equation}
whose normal-ordered matrix elements are readily evaluated using the symbolic rules of Sec.~III.A.
With $\mathbf{H}_{n+1}^{(n)}$ in hand, Steps~1--5 repeat recursively up to the desired order.
\end{enumerate}
}

\subsection{Maximal similarity}
\label{subsec:MS}
The two preceding sections were developed for purely numerical manipulation without any constraints; in this section we impose maximal similarity as a physical constraint.
Since a unitary transformation preserves only the spectrum, with no constraint on which eigenvector should correspond to which initial state, many gauge choices have been made implicitly along the way; \rev{in other words, it is not uniquely defined.}
More importantly, physical interpretation in quantum mechanics depends heavily on the choice of basis, so if one chooses the correspondence at random, \textit{e.g.}, when level crossing occurs, the result can hardly be useful.
We therefore establish maximal similarity as a criterion to guide NCT.

\rev{
Since this concept is defined through basis overlaps, we establish the procedure directly for the overall unitary transformation $\mathbf{U}_n$ obtained at order $n$ in Sec.~\ref{sec:matrix}.
Suppressing the sector subscript $n$ on the ordered $n$-particle basis labels $I, J$ for brevity, $\mathbf{U}_n$ transforms the Hamiltonian and basis states from the $(n-1)$-body dressed representation to the $n$-body dressed representation according to
\begin{equation}
    \mathbf{H}_n^{(n)}=\mathbf{U}_n\mathbf{H}_n^{(n-1)}\mathbf{U}_n^{\dagger},
    \quad
    \ket{J^{(n)}}
    =\sum_I\ket{I^{(n-1)}}(\mathbf{U}_n^{\dagger})_{IJ}.
    \label{eq:discrete-unitary-flow}
\end{equation}
The degree of similarity between the transformed basis $\{\ket{J^{(n)}}\}$ and the input basis $\{\ket{I^{(n-1)}}\}$ is measured by the diagonal square norm
\begin{equation}
    S(\mathbf{P})
    =\sum_{I}\left|\mathbf{S}_{II}(\mathbf{P})\right|^2,
    \label{eq:assignment-similarity}
\end{equation}
of the permuted overlap matrix
\begin{equation}
    \mathbf{S}_{IJ}(\mathbf{P})
    =\sum_{J^\prime}\braket{I^{(n-1)} | J^{\prime(n)}}\mathbf{P}_{J^\prime J}
    =(\mathbf{U}_n^{\dagger}\mathbf{P})_{IJ},
    \label{eq:overlap_under_permutation}
\end{equation}
where $\mathbf{P}$ is a permutation matrix.
Maximal similarity is achieved by maximizing $S(\mathbf{P})$ over $\mathbf{P}$, for example through the well-known Hungarian algorithm~\cite{enwiki:1375874851}, which has complexity $\mathcal{O}(D^3)$ for a $D$-dimensional sector and finds the globally optimal one-to-one assignment.

In addition, we impose a phase convention via a diagonal unitary matrix $\mathbf{\Theta}$,
\begin{equation}
    \mathbf{P}\to\mathbf{P\Theta},
\end{equation}
chosen such that every diagonal element of $\mathbf{S}_{IJ}(\mathbf{P\Theta})$ is real and nonnegative, ensuring that the phase of each transformed basis state is also maximally aligned with the previous order.
Altogether, the gauge-fixed unitary transformation is given by
\begin{equation}
    \widetilde{\mathbf{U}}_n^{\dagger}=\mathbf{U}_n^{\dagger}\mathbf{P\Theta},
    \label{eq:aligned-unitary}
\end{equation}
which preserves the diagonality of $\mathbf{H}_n^{(n)}$ while simply permuting its eigenvalues.
In the order-by-order matrix procedure of Sec.~\ref{sec:matrix}, this gauge fixing is applied to $\mathbf{U}_n$ before taking the matrix logarithm in Eq.~\ref{eq:A_matrix} so that the extracted generator $\mathbf{A}_n = \log\widetilde{\mathbf{U}}_n$ and the resulting dressed particles $\tilde{c}_i^{(n)}$ remain maximally similar to those of order $n-1$.
}

The above simple recipe can be further improved by performing an internal rotation within any degenerate subspace.
This can be performed using, for example, the singular-value decomposition of the subspace-overlap matrix.
Detailed discussion on systems with massive degeneracy will be presented elsewhere~\cite{Yangprep2026}.

\section{Typical applications}
Now, one can in principle apply NCT to any model provided that a suitable rotation angle is known for eliminating the unwanted off-diagonal terms.
In reality, most problems of interest are strongly correlated, so setting the angle according to Eq.~\ref{eq:Jacobi-choice}, which can involve large-angle rotations, is not an optimal choice.
A natural numerical strategy is therefore to apply successive finite-step rotations that gradually drive the Hamiltonian toward a more diagonal form.
This strategy does not require a naturally small physical parameter; only the numerical step size needs to be sufficiently small for the results to converge.
The finite-step approach also permits the truncation of higher-order nested commutators in Eq.~\ref{eq:bch}.
Below we introduce three typical applications of these numerical tools, with various choices of generators~\cite{glazekRenormalization1993,wegnerFlowequations1994,whiteNumerical2002,monthusFlow2016}.

\subsection{Deriving effective Hamiltonians}
\label{sec:loweff}
Historically, canonical transformations have proved extremely useful for deriving effective models from microscopic Hamiltonians~\cite{schriefferRelation1966,frohlichElectrons1954,harrisSingleParticle1967}.
This success stems from their ability to extract the relevant dynamical information in a concise form.
The limitations of analytical derivations are equally clear: higher-order commutators in Eq.~\ref{eq:bch} generally do not form a closed algebra, so most analytical treatments are essentially perturbative.
With a numerical implementation, one can in principle approach more realistic problems in a well-controlled way.
Specifically, NCT is used here to eliminate couplings between clearly distinct dynamical variables, so that a projective description is well defined.

Here, we use the derivation of a low-energy effective theory as a concrete example.
First, one has to specify the blocks. 
Let $P_{L}$ be the low-energy projector, with $P_{L}^{2}=P_{L}$, and $P_{H}=1-P_{L}$.
The Hamiltonian can be rewritten as
\begin{align} H & =(P_{L}+P_{H})H(P_{L}+P_{H})\nonumber \\ & =P_{L}HP_{L}+P_{H}HP_{H}+P_{L}HP_{H}+P_{H}HP_{L}.
\label{eq:projected-h} 
\end{align} 
The last two terms couple the two distinct energy sectors.
To remove such terms, we use a basic ansatz
\begin{equation} 
A=\rev{\Delta l}(P_{L}HP_{H}-P_{H}HP_{L}),
\label{eq:projector-generator} 
\end{equation} 
where $\rev{\Delta l}\ll1$ is the step size.
Successive application of Eq.~\ref{eq:projector-generator} with an appropriate sign produces the desired block-diagonal Hamiltonian, 
\begin{equation}
\tilde{H}_{\textit{eff}}=P_L\tilde{H}P_L+P_H\tilde{H}P_H.
\end{equation}
In retrospect, we find that this choice resembles the Toda generator~\cite{monthusFlow2016}, since it does not include any energy information, and the direction, \rev{given by the sign convention of each off-diagonal term in Eq.~\ref{eq:projector-generator}}, remains fixed during the procedure.
An advantage of this choice is that it preserves the sparsity of the representation and hence prevents the Hamiltonian from rapidly developing system-spanning correlations; equivalently, it retains the locality of the dressed particles as much as possible.

Unlike the Schrieffer--Wolff transformation~\cite{schriefferRelation1966}, whose consistency requires a small physical parameter, the present approach can explore regimes such as $t\sim U$ without convergence problems.
Here, the error due to the truncation of higher-order nested commutators in Eq.~\ref{eq:bch} is controlled by the finite step size $\rev{\Delta l}$ rather than by a physical parameter such as $t/U$.
As a result, off-diagonal couplings can be systematically suppressed.
In the infinitesimal limit, retaining only the first-order term in Eq.~\ref{eq:bch} becomes exact, which is essentially the idea of flow equations~\cite{wegnerFlowequations1994,whiteNumerical2002}.
Thus, the method can recover the perturbative effective Hamiltonian in the appropriate limit while extending smoothly into regimes where perturbation theory cannot be justified.
An example is given in Sec.~\ref{sec:loweff_twosites}.

\subsection{Eigen-particle representation}
In contrast to the partially diagonalized form discussed above, we now introduce the notion of an $n$-body diagonal eigen-particle representation.
\subsubsection{Introduction to the eigen-particle representation}
In the eigen-particle representation, the Hamiltonian can be written as 
\begin{align} \tilde{H}=\sum_{l_{1}}\epsilon_{l_{1}}\tilde{c}_{l_{1}}^{\dagger}\tilde{c}_{l_{1}}+\frac{1}{2!}\sum_{l_{1}l_{2}}\epsilon_{l_{1}l_{2}}\tilde{c}_{l_{1}}^{\dagger}\tilde{c}_{l_{2}}^{\dagger}\tilde{c}_{l_{2}}\tilde{c}_{l_{1}}\nonumber\\ 
+\frac{1}{3!}\sum_{l_{1}l_{2}l_{3}}\epsilon_{l_{1}l_{2}l_{3}}\tilde{c}_{l_{1}}^{\dagger}\tilde{c}_{l_{2}}^{\dagger}\tilde{c}_{l_{3}}^{\dagger}\tilde{c}_{l_{3}}\tilde{c}_{l_{2}}\tilde{c}_{l_{1}}+\cdots,
\label{eq:eigen-representation} 
\end{align} 
where $\epsilon_{l_1\cdots l_n}$ is the diagonal coefficient of the \rev{$n$-body} operator.
To our knowledge, closely related representations appeared in the earlier literature~\cite{luttingerMeanOccupationNumber1968,kannoMethod1969}, but they have not become standard in numerical many-body calculations.
The coefficient $\epsilon_{l_{1}}$ is now the energy of an isolated eigen-particle and describes free-particle motion.
The coefficient $\epsilon_{l_{1}l_{2}}$ is the irreducible correlation energy that appears only when both eigen-particles are present.

The diagonal form immediately implies that, in an $n$-particle system, all eigenstates are direct-product states of eigen-particles:
\begin{equation}
\ket{\psi_{i_{1}\cdots i_{n}}}=\tilde{c}_{i_{1}}^{\dagger}\cdots\tilde{c}_{i_{n}}^{\dagger}\ket{0},
\end{equation}
and the corresponding eigenenergy is the sum of all diagonal coefficients whose index sets are contained in $\{i_{1},\ldots,i_{n}\}$, up to \rev{$n$-body order}.
This representation has been used in a few works~\cite{serbynLocal2013,husePhenomenology2014,rademakerExplicit2016,heggGeometric2021, fanbogoliubov2026}.

In fact, Fermi-liquid theory can be viewed as a two-body reduction of the eigen-particle representation, from one to three-dimensions~\cite{heidbrinkLandaus2002, kehreinFlow2006}.
One can connect $\epsilon_{l_1l_2}$ to the Landau energy functional by assuming that retaining only two-body processes
\begin{equation}
    H=\sum_k\epsilon_k n_k
    +\rev{\frac{1}{2}}\sum_{k,k'}f_{k,k'} n_k n_{k'}
\label{eq:FL}
\end{equation}
is quantitatively sufficient.
The energy functional can then be interpreted as the many-body excitation energy $E=\sum_k\epsilon_k\delta n_k+\rev{1/2}\sum_{k,k'}f_{k,k'}\delta n_k\delta n_{k'}$ measured relative to the ground state, \textit{i.e.}, a filled Fermi sea, where $\delta n_k$ is the deviation of the occupation from the Fermi--Dirac distribution.

\subsubsection{\rev{Order-by-order} diagonalization}
\label{sec:order-by-order}
Theorem~\ref{them:two} motivates us to develop \rev{an order-by-order} procedure that brings any Hamiltonian into the eigen-particle representation.
Taking the Hubbard model as an example, we achieve one-body diagonalization simply by going to momentum space:
\begin{equation}
H_d^{(1)}=\sum_{k\sigma}\epsilon_{k}c_{k\sigma}^{\dagger}c_{k\sigma}+\sum_{kpq}g_{kpq}c_{k+q\uparrow}^{\dagger}c_{p-q\downarrow}^{\dagger}c_{p\downarrow}c_{k\uparrow}.
\label{eq:Hubbard}
\end{equation}  
The remaining two-body off-diagonal terms are then removed by a collection of anti-Hermitian generators of the form 
\begin{equation} 
A=\rev{\Delta l} \theta\left(c_{k+q\uparrow}^{\dagger}c_{p-q\downarrow}^{\dagger}c_{p\downarrow}c_{k\uparrow}-\mathrm{h.c.}\right),
\label{eq:pair-generator} 
\end{equation}
where $\theta$ may be chosen according to the White generator~\cite{whiteNumerical2002}:
\begin{equation}
    \theta = \mathbf{H}_{IJ}/(E_I-E_J),
    \label{eq:white-generator}
\end{equation}
and $I$ and $J$ represent the two-particle states that are connected by this coupling.
This choice can yield a fully diagonal representation as long as the energy levels are well separated.

After the two-body sector has been diagonalized, the \rev{two-body} coefficients encoding its irreducible two-body dynamics are fixed.
The procedure is repeated in the three-particle sector to determine the \rev{three-body} coefficients.
As shown in Sec.~\ref{sec:matrix}, this produces the sequence
\[ H\rightarrow H_{d}^{(1)}\rightarrow H_{d}^{(2)}\rightarrow H_{d}^{(3)}\rightarrow\cdots. \]
Because \rev{lower-order} coefficients, once identified, can apply in principle to any $N\,(\geq n)$-particle system, this organization of information is more efficient for qualitative studies than the traditional exact-diagonalization approach.

Importantly, the resulting Hamiltonian and eigen-particles satisfy many physical constraints.
For a translationally invariant number-conserving Hamiltonian, each generated term conserves total particle number and momentum.
Consequently,
\begin{align}
    N & =\sum_{k\sigma}c_{k\sigma}^{\dagger}c_{k\sigma}=\sum_{k\sigma}\tilde{c}_{k\sigma}^{\dagger}\tilde{c}_{k\sigma},\nonumber \\ 
    P & =\sum_{k\sigma}\hbar kc_{k\sigma}^{\dagger}c_{k\sigma}=\sum_{k\sigma}\hbar k\tilde{c}_{k\sigma}^{\dagger}\tilde{c}_{k\sigma}.
    \label{eq:number-momentum}
\end{align}
These conservation laws also constrain the structure of eigen-particles.
In momentum space, the many-body dressing structure
\rev{
\begin{equation} 
\tilde{c}_{k\sigma}=c_{k\sigma}+\sum_{k_{1}k_{2}\sigma_1}C_{k}(k_{1},k_{2})c_{k_{1}+k_2-k\sigma_1}^{\dagger}c_{k_{2}\sigma_1}c_{k_{1}\sigma}+\cdots,
\label{eq:eigen-particle-expansion} 
\end{equation} 
while the dressing amplitude $C_k$ automatically satisfies momentum conservation.
}

\subsection{$N$-body renormalization group flow}
\label{subsec: MBRG}
\rev{
While the preceding approach is natural for systems with long-range coherence, it can be awkward for MBL and strongly correlated systems. 
For example, bound-state solutions can emerge beyond a simple one-body description. 
If one insists on using the order-by-order procedure, the resulting eigenstates can contain substantial superpositions, contrary to the maximal-similarity criterion proposed in Sec.~\ref{subsec:MS}, because an individual particle's momentum is no longer a good quantum number for the system as a whole.

The fundamental issue is that the starting basis is overly coherent. 
Although the momentum basis is natural for weakly interacting systems Eq.~\ref{eq:FL}, if a system lies far from this fixed point from the conventional renormalization-group perspective, subsequent dressing becomes unwieldy, and useful information is usually extracted by identifying divergent behavior~\cite{wilsonRG1975}.

A more consistent approach is to start from the UV representation and then absorb less relevant, typically faster, quantum fluctuations to renormalize the dynamics. 
To this end, we use the Wegner generator~\cite{wegnerFlowequations1994}; owing to its explicit energy separation, it shares a similar philosophy with the conventional renormalization-group method, albeit from a distinct perspective~\cite{kehreinFlow2006}.

The central idea is to generate an infinitesimal unitary transformation that gradually drives the Hamiltonian toward a diagonal representation.
For the Hamiltonian, this is written as
\begin{equation}
    \frac{dH(l)}{dl}=[A(l),H(l)],
    \label{eq:flow_eq}
\end{equation}
where $l$ is an external flow parameter.
}
The original Wegner generator~\cite{wegnerFlowequations1994} is given by  
\begin{equation}
    A(l)=[H_{d}(l),H(l)],
    \label{eq:wegner_gen}
\end{equation}
where $H_{d}$ is the diagonal part of the Hamiltonian. 
In the matrix representation, this gives
\begin{equation}
    \mathbf{A}_{IJ}=(E_{I}-E_{J})\mathbf{H}_{IJ}.
\end{equation}
Using Eqs.~\ref{eq:flow_eq} and \ref{eq:wegner_gen}, one can prove that, to leading order in $\mathbf{H}_{IJ}$, an off-diagonal element obeys
\begin{equation}
    \frac{d\mathbf{H}_{IJ}}{dl}\simeq-(E_{I}-E_{J})^{2}\mathbf{H}_{IJ}. 
    \label{eq:wegner-flow}
\end{equation}
Thus, couplings between well-separated energy sectors are suppressed exponentially, while couplings between exactly or nearly degenerate states are extremely robust.
By contrast, White's proposal, Eq.~\ref{eq:white-generator}, which is essentially a finite-step version of Jacobi's choice, creates a different flow in parameter space:
\begin{equation}
    \frac{d\mathbf{H}_{IJ}}{dl}\simeq-\mathbf{H}_{IJ}. 
    \label{eq:white-flow}
\end{equation}
Because it does not depend on the energy difference, this procedure suppresses all off-diagonal elements on roughly the same scale in $l$, and hence yields a numerically more efficient generator~\cite{whiteNumerical2002}.

Despite the numerical advantage of the White flow, we use the Wegner flow for two physical reasons.
First, the Wegner flow can be viewed as an RG procedure because it naturally separates energy scales, as noted above.
Equation~\ref{eq:wegner_gen} shows that this flow progressively rotates couplings with large energy differences, allowing the low-energy description to converge more rapidly.
Second, because the Wegner flow intrinsically protects initially degenerate states, it generally preserves all quantum numbers of the bare particles.
Consider the two-site Hubbard model in momentum space, Eq.~\ref{eq:two-site-initial}, as an example.
Initially, as one can easily verify, $c_{a\uparrow}^{\dagger}$ and $c_{a\downarrow}^{\dagger}$ are related by the SU(2) symmetry of the original Hamiltonian.
However, the two-body channel contains a coupling between $\ket{a\uparrow, b\downarrow}$ and $\ket{a\downarrow, b\uparrow}$. The Wegner flow protects this term from complete elimination, whereas the White flow eliminates it, producing an asymmetry in the many-body structure of the dressed particles.
For a finite-size calculation, such terms may appear to require elimination to reach an eigen-representation. From the perspective of the thermodynamic limit, however, a symmetric dressed structure is preferable because such symmetry may be restored in this limit.

This protection of degeneracies, which is absent in the White flow, suggests that the Wegner flow can reproduce thermodynamic behavior more faithfully.
Consider the Heisenberg antiferromagnet.
In a finite-size calculation, a N{\'e}el state is not an exact ground state because the quantum coupling never vanishes.
Nevertheless, N{\'e}el order is observed experimentally in the spontaneously symmetry-broken phase.
This apparent discontinuity arises because some couplings eliminated by exact diagonalization operate on time scales inaccessible to experiments.
As the system size increases, the coupling between symmetry-related states scales as $1/V$, $V$ being the system size, implying that the associated quantum splitting is not a physical observable in the thermodynamic limit.
In the Wegner flow, N{\'e}el states remain degenerate while the coupling evolves.
This example shows that full diagonalization can sometimes obscure the appropriate scaling behavior because it does not incorporate the relevant time scale.

Interestingly, we find that the Wegner and sign flows~\cite{monthusFlow2016} tend to preserve maximal similarity locally (at every small finite step), and in general lead to global maximal similarity if no degeneracy exists in the initial basis.
The local maximal-similarity property is a consequence of the following theorem:
\rev{
\begin{theorem}[Maximal-similarity ordering]
For a unitary transformation $\mathbf{U}$, if
\begin{equation}
    \delta\equiv
    \lVert\mathbf{U}-\mathbf{I}\rVert_2<\frac{1}{2},
\end{equation}
the identity permutation is the unique maximizer of
$S(\mathbf{P})$.
\label{them:maximum-similarity}
\end{theorem}

\begin{proof}
Writing $\mathbf{U}=\mathbf{I}+\bm{\Delta}$ and denoting $\mathbf{S}_{IJ}\equiv \mathbf{S}_{IJ}(\mathbf{I})=(\mathbf{U}^{\dagger})_{IJ}$ gives
\begin{equation}
    \left|\mathbf{S}_{II}\right|\geq 1-\delta,
    \qquad
    \left|\mathbf{S}_{IJ}\right|\leq\delta
    \quad (I\neq J),
    \label{eq:overlap-bounds}
\end{equation}
where $J=\mathbf{P}(I)$, because every matrix element of $\bm{\Delta}$ is bounded by its operator norm.

For a nonidentity permutation, let
$T=\{I:\mathbf{P}(I)\neq I\}$
be its set of moved indices.
The contributions from fixed indices cancel in the difference, and therefore
\begin{align}
    S(\mathbf{I})-S(\mathbf{P})
    &=
    \sum_{I\in T}
    \left(
        \left|\mathbf{S}_{II}\right|^2-\left|\mathbf{S}_{IJ}\right|^2
    \right)
    \nonumber\\
    &\geq
    |T|\left[(1-\delta)^2-\delta^2\right]
    \nonumber\\
    &=|T|(1-2\delta)>0.
    \label{eq:similarity-proof}
\end{align}
Thus no nonidentity permutation reaches the similarity of the transported ordering.
\end{proof}
}

For a continuous unitary flow,
\begin{equation}
    \frac{d\mathbf{U}}{dl}
    =\mathbf{A}(l)\mathbf{U}(l),
\end{equation}
with a bounded anti-Hermitian generator, the local propagator obeys
\begin{equation}
    \mathbf{U}(l+dl,l)
    =
    \mathbf{I}
    +dl\,\mathbf{A}(l)
    +\mathcal{O}(dl^2).
\end{equation}
Consequently, Theorem~\ref{them:maximum-similarity} applies at every $l$ when the step is sufficiently small, and $\mathbf{A}(l)$ cannot exhibit the singular behavior of the White generator.

\rev{In practice, one can use the result of Eq.~\ref{eq:wegner_gen} as the preferred angle and perform the corresponding operator transformation in the symbolic representation.
The advantage of such an implementation compared to the typical flow equation is that there is ideally no operator-order truncation, even though it is expensive.} 
Thus, when the flow equation has a poor radius of convergence, it physically indicates that the relevant information lies beyond the current truncation scheme and, operationally, that the truncation \rev{order} must be extended.
In the NCT formulation, however, one need not be concerned about truncation even if the \rev{lower-order} part does not provide an accurate description.
Instead, one can simply continue diagonalizing the \rev{higher-order} part without recalculating the \rev{lower-order} part.
This provides a systematic route for improving the description without assuming an \textit{a priori} closed algebra.

\rev{

\section{Suitable implementations for applications}

\begin{figure}
    \centering
    \includegraphics[width=\linewidth]{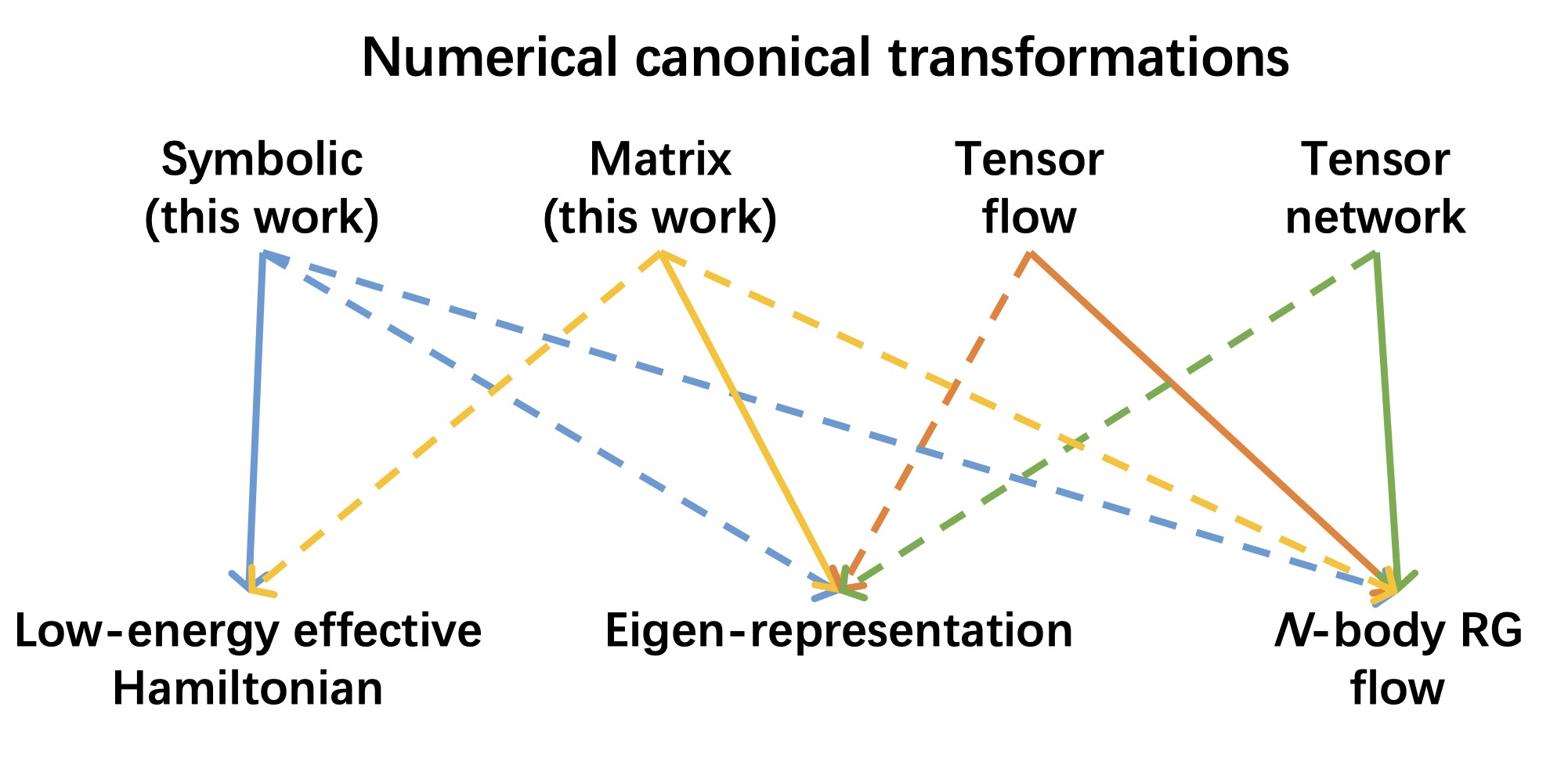}
    \caption{\textcolor{blue}{Summary of suitable implementations of numerical canonical transformation for common applications.
    Dashed arrows indicate potential applicability, while solid arrows suggest the best suitability in typical cases.}}
    \label{fig:NCT_summary}
\end{figure}

Given the wide variety of applications and the available numerical implementations (presented above and in current literature\,\cite{Serkan2016EntanglementCU, HamiltonQuant2023,LiuCon2026,thomsonLocal2023,thomsonUnravelling2024}), one should choose the most suitable implementation for the particular application on the specific system of interest.
Figure\,\ref{fig:NCT_summary} summarizes the suitability of available implementations and the common applications for typical cases.

Generally speaking, symbolic implementation is most efficient when the amount of information remains sparse, such as deriving a low-energy effective Hamiltonian through integrating out well-defined high-energy effects.
On the other hand, the tensor-based implementation is superior in following the RG flow of the dense full $N$-body information.

In principle, given the abundantly available, hardware-optimized matrix diagonalization routines, such as BLAS, LAPACK, and MKL, the matrix implementation presented above should be the most efficient in reaching an eigen-representation.
Nonetheless, its order-by-order procedure renders it less suitable to simultaneously follow all $N$-body information during the flow.
}

\section{Representative examples}
\subsection{Two-site Hubbard model}
We first solve the two-site Hubbard model from the perspectives described in Secs.~\ref{sec:loweff} and \ref{sec:order-by-order} to demonstrate some of the essential points, even for this simple model.
\subsubsection{Beyond the perturbative limit}
\label{sec:loweff_twosites}
The purpose of this exercise is to show that, even in the limit $t\sim U$, the decoupling remains useful for understanding emergent physics and that this representation can be smoothly continued from the strong- to the weak-coupling regime.
In the large-$U$ regime, the leading dynamics are the charge fluctuations between the low-energy sector, which excludes double occupancy,
\begin{equation}
P_{L}=(1-n_{1\uparrow}n_{1\downarrow})(1-n_{2\uparrow}n_{2\downarrow}),
\end{equation}
and the high-energy sector.
Even though there is no energy gap in the current parameter regime, the blocks with distinct constraints are still well defined; hence, eliminating the coupling between them remains mathematically meaningful.
After the block diagonalization, a superexchange interaction persists in the subspace with no double occupancy:
\begin{equation}
H_{se}=P_{L}J\left(\mathbf{S}_{1}\cdot\mathbf{S}_{2}-\frac{1}{4}n_{1}n_{2}\right)P_{L}.
\end{equation}
For the numerical calculation, we set $t=1$ and $U=1$. \rev{The calculation is terminated once the largest coefficient in the off-diagonal block falls below $10^{-2}$, with a tolerance of $ 10^{-4}$ for the full Hamiltonian.
The transformation is performed algebraically: because the finite step size \(\Delta l\) permits a truncation of Eq.~\ref{eq:bch}, the expansion is retained implicitly to second order in this example and in Sec.~\ref{sec:nickelates}.}

\begin{figure}[t]
\centering
\includegraphics[width=0.8\columnwidth]{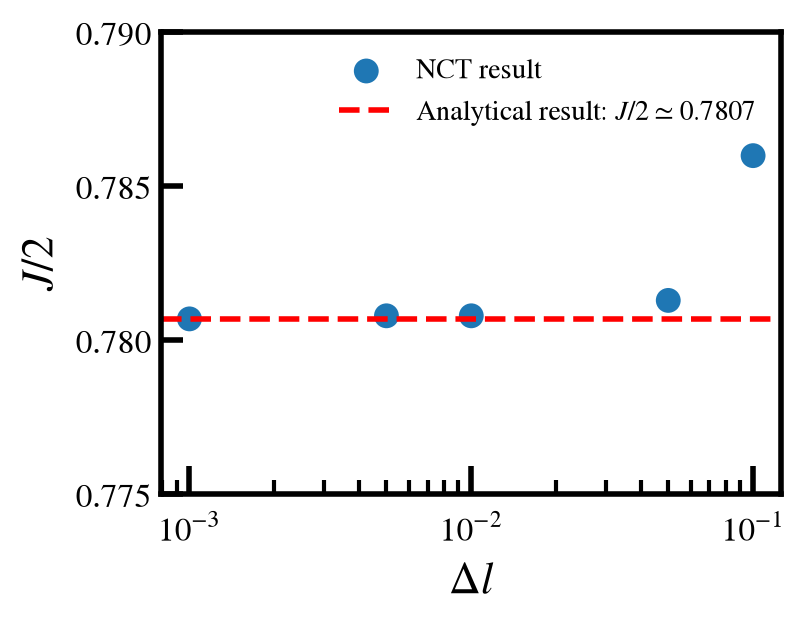}
\caption{Two-site Hubbard benchmark for $t=1$ and $U=1$.
Numerical block diagonalization shows that superexchange converges to the exact result as the step size is reduced.}
\label{fig:beyond_PT}
\end{figure}

Unlike the perturbative result, which gives $J/2=2t^{2}/U=2$, the NCT result in Fig.~\ref{fig:beyond_PT} shows that the numerical value of the superexchange saturates near $0.781$ as the finite step size decreases, in agreement with the exact analytical two-site solution, $\frac{1}{4}\left(\sqrt{U^{2}+(4t)^{2}}-U\right)\simeq0.7807$.
This simple illustration shows, first, that NCT can access nonperturbative regimes in which the traditional analytical canonical-transformation approach would fail and, more importantly, that superexchange can be viewed as a robust emergent phenomenon even in the weak-coupling regime.

\subsubsection{Eigen-particle representation}
Next, we use the \rev{order-by-order} procedure to find the eigen-particle representation of the present model.
Here, we consider the large-$U$ limit, $t=1$ and $U=10$.
We label the one-body diagonal representation using bonding $b$ and antibonding $a$ orbitals (or $k=0,\pi$).
In the one-body diagonal basis, the Hamiltonian is
\begin{align}
H_{d}^{(1)} =&\sum_{\sigma}(n_{a\sigma}-n_{b\sigma})
+5\sum_{\alpha,\beta \in \{a,b\}}n_{\alpha\uparrow}n_{\beta\downarrow}\nonumber \\ 
+&5\left(\rev{c_{a\uparrow}^{\dagger}c_{b\downarrow}^{\dagger}c_{b\uparrow}c_{a\downarrow}}+c_{a\uparrow}^{\dagger}c_{a\downarrow}^{\dagger}c_{b\downarrow}c_{b\uparrow}+\mathrm{h.c.}\right).
\label{eq:two-site-initial} 
\end{align}
A \rev{two-body} diagonalization using White's choice, which also conveniently yields a diagonal \rev{three-body} part, generates
\begin{align} 
H_d^{(3)}= & \sum_{\sigma}(\tilde{n}_{a\sigma}-\tilde{n}_{b\sigma})\nonumber \\ & +1.61\,\tilde{n}_{b\uparrow}\tilde{n}_{b\downarrow}+8.39\,\tilde{n}_{a\uparrow}\tilde{n}_{a\downarrow}+10\,\tilde{n}_{b\uparrow}\tilde{n}_{a\downarrow}\nonumber \\ & +1.61\,\tilde{n}_{a\uparrow}\tilde{n}_{a\downarrow}\tilde{n}_{b\downarrow}-8.39\,\tilde{n}_{a\uparrow}\tilde{n}_{a\downarrow}\tilde{n}_{b\uparrow}\nonumber \\ & -1.61\,\tilde{n}_{a\downarrow}\tilde{n}_{b\uparrow}\tilde{n}_{b\downarrow}+8.39\,\tilde{n}_{a\uparrow}\tilde{n}_{b\uparrow}\tilde{n}_{b\downarrow}.
\label{eq:two-site-diagonal} 
\end{align} 
For a system with $M$ one-body degrees of freedom, we observe that the eigen-representation generally terminates at \rev{$(M-1)$-body order}.
Clearly, the transformed Hamiltonian in the eigen-particle representation, Eq.~\ref{eq:two-site-diagonal}, properly satisfies Theorem~\ref{them:three}.
The complete spectrum can be read directly from Eq.~\ref{eq:two-site-diagonal}. Table~\ref{tab:local-spectrum} lists the eigenenergies in each particle-number sector.

Note that, in this new representation, eigen-particles lose the conventional symmetry.
That is to say, in the original representation, $c_{a\uparrow}$ and $c_{a\downarrow}$ are interchangeable because of the apparent SU(2) symmetry of the initial Hamiltonian, Eq.~\ref{eq:two-site-initial}.
However, in the final Hamiltonian, $\ket{a\uparrow, b\downarrow}$ and $\ket{a\downarrow, b\uparrow}$ are clearly no longer degenerate. This necessarily causes the many-body fluctuations inside $\tilde{c}_{a\uparrow}$ and $\tilde{c}_{a\downarrow}$ to develop asymmetric structures, which are characteristic of the eigen-representation.
\begin{table}[H]
\centering
\small
\begin{tabular}{c|l}
$N_p$ & spectrum $E$ \\
\hline
1 & $-1,\,-1,\,1,\,1$ \\
2 & $-0.39,\,0,\,0,\,0,\,10,\,10.39$ \\
3 & $9,\,9,\,11,\,11$ \\
4 & $20$
\end{tabular}
\caption{\rev{Complete spectrum resolved by particle-number $N_p$, for Hubbard model at $t=1, U=10$.} }
\label{tab:local-spectrum}
\end{table}

\subsection{Ionic spin fractionalization in La$_3$Ni$_2$O$_7$}
\label{sec:nickelates}
The first realistic example focuses on bilayer nickelates, a recently discovered family of high-temperature superconductors~\cite{sunSignatures2023}.
This problem is well suited to an effective-Hamiltonian perspective because superconductivity appears only in the high-pressure phase, indicating interesting emergent behavior.
The low-energy dynamics must therefore change substantially between the low- and high-pressure regimes, and such a bifurcation should be visible in the effective Hamiltonian.
In practical terms, pressure continuously tunes the hopping parameters in the \textit{ab initio} Hamiltonian.
A theoretical treatment therefore inevitably encounters nonperturbative regimes, making NCT a natural tool for this problem.

\subsubsection{eV scale}
At the Hartree scale, the relevant local Hamiltonian extracted from DFT calculations is
\begin{widetext}
\begin{align} H= & \sum_{i\sigma}\epsilon_{i}c_{i\sigma}^{\dagger}c_{i\sigma}+\sum_{l\sigma}(-1)^{l}t_{pd}(c_{zl\sigma}^{\dagger}c_{p\sigma}+\mathrm{h.c.})\nonumber  -J_{H}\sum_{l}\left(\mathbf{S}_{xl}\cdot\mathbf{S}_{zl}+\frac{1}{4}n_{xl}n_{zl}\right)\nonumber \\ & \rev{+U_{dd}\sum_{l}\left(n_{xl\uparrow}n_{xl\downarrow}+n_{zl\uparrow}n_{zl\downarrow}\right)
+U_{dd}\sum_{l\sigma\sigma'}n_{xl\sigma}n_{z l \sigma'}}+U_{pp}n_{p\uparrow}n_{p\downarrow}.
\label{eq:nickelate-hartree} 
\end{align} 
\end{widetext}
Here, $x$ denotes the Ni $d_{x^{2}-y^{2}}$ orbital, $z$ denotes the Ni $d_{3z^{2}-r^{2}}$ orbital, $p$ denotes the apical oxygen $p_{z}$ orbital, and $l=1,2$ labels the layer.
\rev{
The first term contains all 5 active orbitals.
As revealed by DFT calculations~\cite{jiangPressure2024}, there is a significant enhancement of $t_{pd}$ in the high pressure phase, so we sweep $t_{pd}$ from 1 to 2.2~eV.
The remaining parameters in Eq.~\ref{eq:nickelate-hartree} are: $\epsilon_{p}=6, \epsilon_{x}=1, \epsilon_{z}=1, J_H = 1, U_{dd}= 6, U_{pp} = 4$; all parameters are in the units of eV.
}

We therefore use NCT to eliminate charge fluctuations between different energy sectors and determine whether the low-energy dynamics differ between the two phases.
At the Hartree scale, the low-energy states contain no extra charge on the Ni atoms in either layer, so the projector is defined as
\begin{equation}
P_{L}=p(x_{1},1)p(x_{2},1)p(z_{1},1)p(z_{2},1)p(p_{z},2),
\end{equation}
where $p(x_1,1)$ denotes that only one particle resides in the $x$ orbital of the first layer. This projector contains terms up to \rev{10-body order}, but the relevant physical particle number can be reduced by defining a particle-hole transformation
\rev{
\begin{equation}
    d_{i\bar{\sigma}}^{\dagger}\ket{0}_{h} \equiv c_{i\sigma}\ket{F}. 
\label{eq:pht}
\end{equation}}
Here, $\ket{F}$ denotes the state in which all five orbitals are fully occupied, and $\ket{0}_{h}$ denotes the hole vacuum.
In the hole representation, the low-energy projector becomes
\begin{equation}
P_{L}=p(x_{1},1)p(x_{2},1)p(z_{1},1)p(z_{2},1)p(p_{z},0).
\end{equation}
In this representation, $P_L H P_L$ need only be retained through \rev{four-body order}, which is substantially easier to interpret than the six-electron picture and also permits a purely symbolic numerical treatment.

\begin{figure}[t]
\centering
\includegraphics[width=0.8\columnwidth]{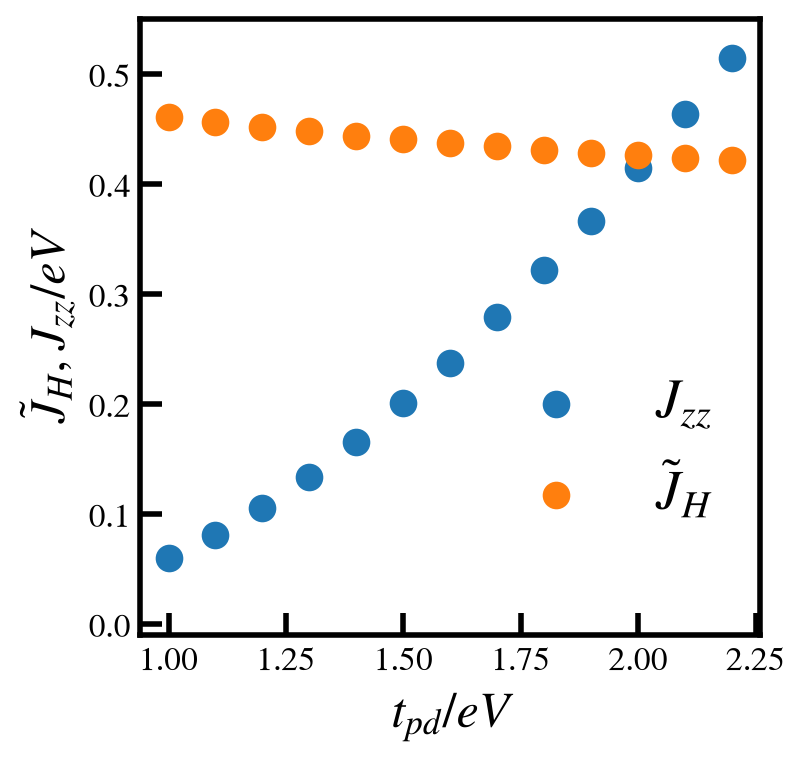}
\caption{Growth of the interlayer superexchange $J_{zz}$ induced by pressure-enhanced $t_{pd}$.
The crossing with the screened Hund scale marks a change in the dominant local correlation channel.}
\label{pic:crossover}
\end{figure}

Using the prescription in Eq.~\ref{eq:projector-generator}, one can systematically integrate out charge fluctuations between the low- and high-energy sectors. 
After the elimination, an interlayer antiferromagnetic coupling $J_{zz}$ between the $z$ orbitals emerges in the low-energy sector,
\rev{
\begin{equation}
    \tilde{H}_{L}=P_{L}\left(-\tilde{J}_{H} \sum_l \mathbf{S}_{xl}\cdot\mathbf{S}_{zl}+J_{zz}\mathbf{S}_{z1}\cdot\mathbf{S}_{z2}\right)P_{L},
    \label{eq:eV-scale}
\end{equation}
while $\tilde{J}_H$ is the renormalized Hund coupling.
}
As expected, the enhanced hopping $t_{pd}$ drives rapid growth of $J_{zz}$; this growth produces a crossover from predominantly intra-atomic to predominantly interatomic correlations, as shown clearly in Fig.~\ref{pic:crossover}.
A leading-order perturbative elimination does not capture the dominance of $J_{zz}$ as $t_{pd}$ grows.

\subsubsection{Sub-eV scale}
Once this bifurcation occurs, it affects the dynamics at even lower energy scales that may be relevant to superconductivity.
We therefore further block-diagonalize the system to eliminate the dominant spin fluctuations in both phases and determine whether a qualitative difference emerges.

In the preceding step, the charge fluctuations associated with $t_{pd}$ were integrated out, leaving spin degrees of freedom active in the lower-energy sector; we therefore consider only spin dynamics below.
In the low-pressure phase, where $\tilde{J}_{H}>J_{zz}$, the spin state within each layer is controlled primarily by the Hund coupling, which favors a local triplet.
The singlet creation operator for the $x$ and $z$ orbitals in one layer can be written as
\begin{equation}
W^{\dagger}=\frac{1}{\sqrt{2}}(X_{\uparrow}^{\dagger}Z_{\downarrow}^{\dagger}-X_{\downarrow}^{\dagger}Z_{\uparrow}^{\dagger}),
\label{eq:intralayer_singlet}
\end{equation} 
and the corresponding low-energy triplet projector is
\begin{equation}
P_{t}\equiv(1-W^{\dagger}_1W_1)(1-W^{\dagger}_2W_2),
\label{eq:projector_low}
\end{equation}
where the index denotes the first or second layer. 
After eliminating couplings between the singlet and triplet sectors in both layers, the low-energy effective Hamiltonian takes the form
\begin{align}
H_{lp}=&P_t(\tilde{J}_{zz}\mathbf{S}_{1}^{(1)}\cdot\mathbf{S}_{2}^{(1)})P_t,
\label{eq:Hef_low}
\end{align} 
where $\mathbf{S}_i^{(1)}$ is an effective spin-1 operator whose definition is given in Appendix C.

In the high-pressure phase, $J_{zz}>\tilde{J}_{H}$.
The $z$ orbitals form an interlayer singlet described by
\begin{equation}
    V^{\dagger}=\frac{1}{\sqrt{2}}(Z_{1\uparrow}^{\dagger}Z_{2\downarrow}^{\dagger}-Z_{1\downarrow}^{\dagger}Z_{2\uparrow}^{\dagger}).
    \label{eq:interlayer_singlet}
\end{equation}  
The corresponding low-energy singlet projector is 
\begin{equation}
    P_{s}  \equiv V^{\dagger}V.
\end{equation}
The formation of the interlayer singlet screens the spin degree of freedom in the $z$ orbital.
As a result, the remaining low-energy spin dynamics are transferred to the interlayer correlation between $x$ orbitals, producing an effective spin-$1/2$ antiferromagnetic interaction,
\begin{equation}
H_{hp}=P_{s}\left(\tilde{J}_{xx}\mathbf{S}_{x1}^{(1/2)}\cdot\mathbf{S}_{x2}^{(1/2)}\right)P_{s},
\label{eq:Hef_high}
\end{equation} 
where $\mathbf{S}_i^{(1/2)}$ is now an effective spin-$1/2$ operator.
Thus, the enhanced interlayer hopping changes the effective spin from 1 to $1/2$.
DFT calculations indicate that the charge carriers reside primarily in the plane.
Our results therefore imply that, in the high-pressure phase, these carriers move in a spin-$1/2$ background, making the relevant description resemble that of the cuprates, another family of high-$T_c$ superconductors.
A more detailed physical discussion of this finding is provided in Ref.~\cite{jiangPressure2024}.

\rev{
\subsection{Mottness via two-body RG flow}
In this section, we apply a two-body RG flow to the repulsive $U$ Hubbard model in one dimension (1D).
We will show that, even at the two-body level, the scaling behavior of a class of diagonal two-body coefficients differs significantly from the Fermi-liquid behavior described by Eq.~\ref{eq:FL}.

As argued in Sec.~\ref{subsec: MBRG}, to properly incorporate quantum dynamics into particle dressing as shown in Eq.~\ref{eq:ct} with Wegner flow, one starts with the real-space representation of the model
\begin{equation}
    H = \sum_{<i,j>\sigma}t c^\dagger_{i\sigma}c_{j\sigma} + U \sum_i n_{i\uparrow}n_{i\downarrow},
    \label{eq:HubbardM}
\end{equation}
where the first term is the typical tight-binding Hamiltonian, with hopping parameter $t$, and the second term is on-site interaction $U$.    
Due to the enormous degeneracies possessed by the one-body part (protected by the translational symmetry of the system), Wegner flow is unable to remove any of the kinetic process, which leads to a longer spacetime version of the one-body basis.
In order to let kinetic and interaction terms compete automatically, we propose to initialize the system with a pre-thermalization step.
The pre-thermalization step is achieved using an exact unitary transformation generated by the anti-Hermitian operator 
\begin{equation}
    A_{i,i+1}=
    \begin{cases}
        +1, \text{for } i\in (0, L/2]; \\
        -1, \text{for } i\in (L/2, L],
    \end{cases}
    \label{eq:gauge_transform}
\end{equation}
assuming $L$ is even, with an overall small rotation angle $\alpha$.
As a result of such transformation, each dressed particle $\tilde{c}_i$ begins to develop a small tail, and its spatial extent is essentially controlled by $\alpha$ as seen from the blue lines in Fig.~\ref{fig:gauge}.
\begin{figure*}[t]
\centering
\includegraphics[width=\textwidth]{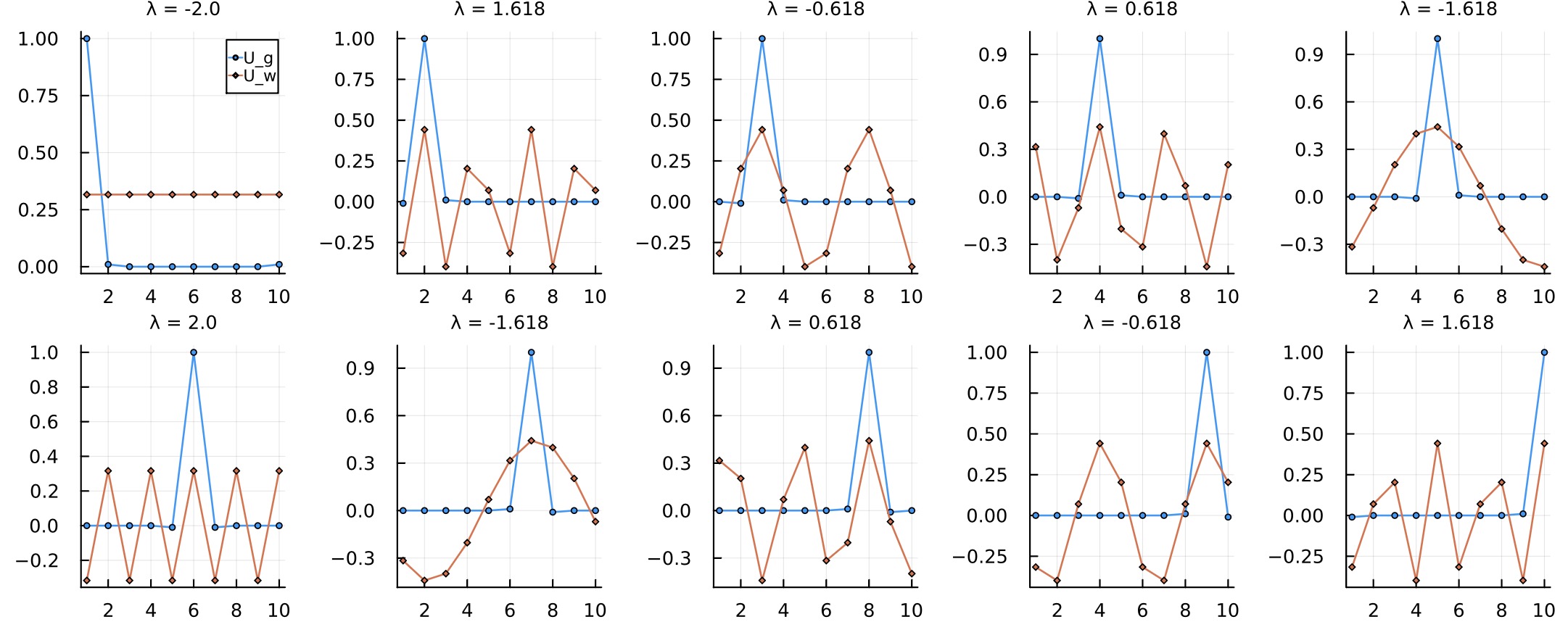}
\caption{\justifying This figure shows the evolution of one-body part of the basis function, $\tilde{c}_i$ for $L=10$ system during the entire many-body RG process. 
Each plot represents a basis in real space coordinate $i=1,\cdots,10$.
The blue lines represent the basis function after the pre-thermalization step obtained by Eq.~\ref{eq:gauge_transform}, and the overall effect is the development of small tails in its real space profile.
The orange lines represent the basis functions after Wegner flow, which are eigenbases for the kinetic energy, and the eigenvalues always have two-fold degeneracy due to inversion symmetry.}
\label{fig:gauge}
\end{figure*}
The purpose of this transformation is to lift all degeneracies except the doublets in symmetry-related sectors, i.e., \(+k/-k\). Thus, before the dynamical renormalization begins, each dressed particle retains both real-space and small momentum-space components.
In some sense, the resulting Hamiltonian after this step is similar to the studies~\cite{ThomsonDisorder2023, thomsonUnravelling2024}, which focused on quantum dynamics of disordered Hubbard models which can exhibit a delocalized phase within certain parameter range.

Now, the Wegner generator $A(l)$ in Eq.~\ref{eq:wegner_gen} at the artificial flow time $l$, can generate the continuous particle renormalization process in one-body and two-body simultaneously due to last step.
To simulate a reasonably sized system in 1D, we adopt the following truncations.
First, we retain terms in Eq.~\ref{eq:bch} up to second order. Second, we retain operators only up to two-body order.
\begin{figure*}[t]
\centering
\includegraphics[width=\textwidth]{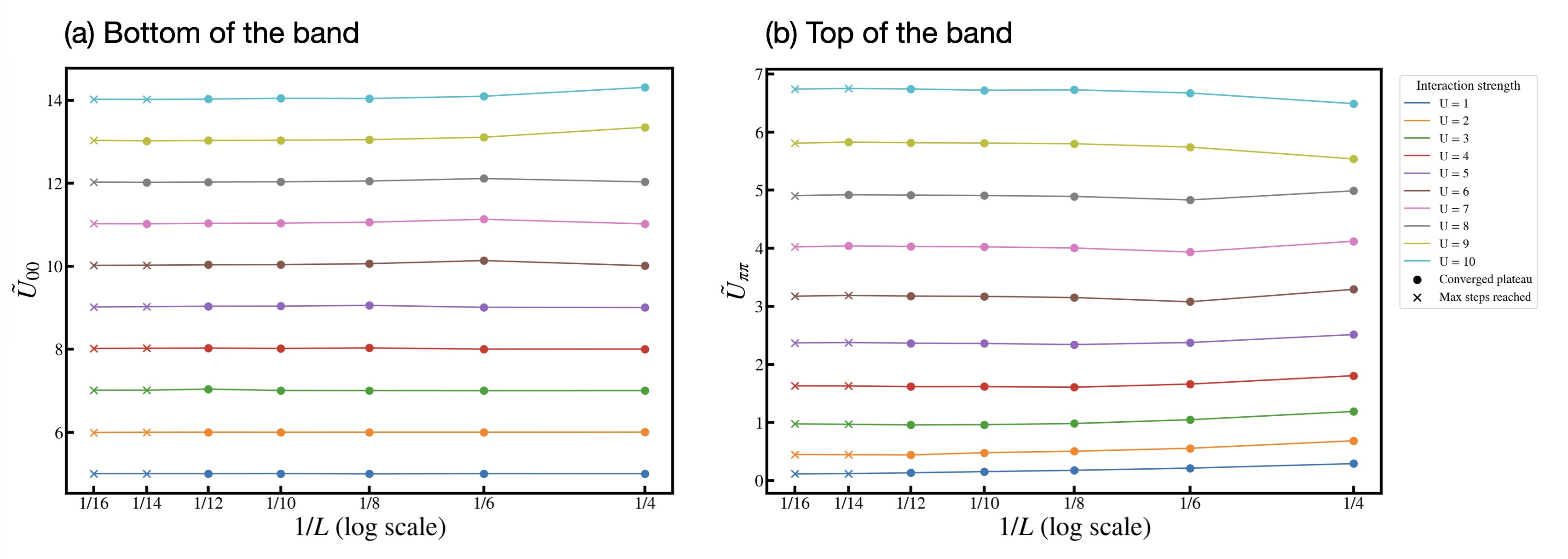}
\caption{\justifying
System-size dependence of the intra-orbital coupling $\tilde{U}_{ii}$ at the two ends of the one-body dispersion, obtained from the two-body-truncated Wegner flow for periodic Hubbard chains of length $L=4$ to $16$ with $t=1$ and $U=1,\dots,10$.
(a) $\tilde{U}_{00}$ for the orbital at the bottom of the band.
(b) $\tilde{U}_{\pi\pi}$ for the orbital at the top of the band.
Circles mark flows that converged to a plateau. Crosses mark flows stopped at the maximum number of steps, for which the value at the final step is shown.
For all $U$ and at both band edges, the coupling approaches a finite, $L$-independent value instead of vanishing as $1/L$. It therefore has the $L^0$ scaling from the weak- to the strong-interaction regime.}
\label{fig:mott}
\end{figure*}

Using the above prescription, we obtain an infrared description 
\begin{equation}
    \tilde{H}=\sum_{i\sigma} \epsilon_i \tilde{c}^{\dagger}_{i\sigma}\tilde{c}_{i\sigma} + \sum_{ij} \tilde{U}_{ij} \tilde{c}^{\dagger}_{i\uparrow}\tilde{c}^{\dagger}_{j\downarrow}\tilde{c}_{j\downarrow}\tilde{c}_{i\uparrow} +
    \mathcal{O}(J),
\end{equation}
to Eq.~\ref{eq:HubbardM}.
It contains the diagonal one-body kinetic energy and an intra-orbital repulsion $\tilde{U}_{ii}$---where each renormalized orbital is now a delocalized, system-spanning standing wave (orange lines in Fig.~\ref{fig:gauge})---together with inter-orbital correlations and residual pair-hopping and spin-exchange terms protected by symmetry.
We find that this intra-orbital repulsion $\tilde{U}_{ii}$ persists from weak to strong interactions in 1D across all one-body degrees of freedom, from the bottom to the top of the band, as shown in Figs.~\ref{fig:mott}(a) and \ref{fig:mott}(b), respectively.
Because of Theorem~\ref{them:three} at the two-body level, this effective dimensional reduction changes the scaling of the corresponding coefficients from the Fermi-liquid behavior, $\mathcal{O}(L^{-1})$, to $\mathcal{O}(L^{0})$.
We interpret this scaling change as a dynamical indicator of Mottness.

The fixed-point structure closely resembles that of the Hatsugai--Kohmoto (HK) model~\cite{hatsugaiExactly1992}, which contains momentum-space diagonal interactions of intra-momentum form. 
Our calculation shows that even though the one-body basis is not exactly momentum, there is a deeper connection why the HK model shares similar charge dynamics and correlation with the more realistic Hubbard model.
For a more detailed discussion, see Ref.~\cite{desousauniversal2025}.
}

\section{Outlook and summary}
One possible future development is to use targeted NCTs to mitigate sign problems in quantum Monte Carlo (QMC) simulations.
From the present perspective, if one can identify how the sign problem arises in a specific representation, NCT may help remove the responsible couplings.
In the resulting dressed picture, QMC may suffer much less from the sign problem. 
The main complication is that observables of interest are generally expressed in a less sparse representation after the transformation.
For this reason, partial (or block) diagonalization is likely to be a more practical route.

Another interesting path would be to determine whether the $N$-body RG-flow approach could bring an initially unsuccessful perturbative treatment, which is necessarily far from the fixed point, into its asymptotic regime, thereby removing any discontinuity or divergence.

We have established two numerical approaches for performing canonical transformations in the second-quantized representation to describe emergent quantum dynamics.
The first directly manipulates abstract operators, whereas the second uses matrix manipulation to overcome the limitations of a sparse representation.
Alongside these approaches, we suggest a procedure for maximizing similarity to obtain the optimal gauge choice needed for a physically desired representation.

We have also surveyed three general applications within this framework.
Finally, we have demonstrated these procedures via three representative examples.
These examples show that NCT is useful not only as a numerical diagonalization tool but also as a way to identify the emergent dynamics that are exposed by dressed particles.

\begin{acknowledgments}
We thank Muhammad Gaffar, Tao Zeng, and Xinyi Li for useful discussions.
This work was supported by the National Natural Science Foundation of China (NSFC) under Grant Nos. 12274287 and 12042507 and by the Innovation Program for Quantum Science and Technology under Grant No. 2021ZD0301900.
\end{acknowledgments}

\appendix

\rev{
\section{Proof of order-by-order trace conservation}
In this section, we give a detailed proof of the trace conservation of the coefficients at every $n$-body order under number-conserving canonical transformations for both fermions and bosons.
Let $M$ be the dimension of the one-body Hilbert space, and assume that the coefficients $v^{(m)}_{i_1\cdots i_m;\,j_1\cdots j_m}$ in Eq.~\ref{eq:ab-initio} are fully antisymmetrized (for fermions) or fully symmetrized (for bosons) in their creation and annihilation indices separately.
Define the $m$-body coefficient trace as the unrestricted diagonal sum
\begin{equation}
    \mathcal{T}^{(m)} \equiv \sum_{i_1,\dots,i_m} v^{(m)}_{i_1\cdots i_m;\,i_1\cdots i_m},
    \label{eq:order-trace-def}
\end{equation}
so that $\mathcal{T}^{(1)} = \sum_i t_{ii}$, $\mathcal{T}^{(2)} = \sum_{ij} v^{(2)}_{ij;ij}$, and $\mathcal{T}^{(3)} = \sum_{ijk} v^{(3)}_{ijk;ijk}$.

Let $H^{(m)}$ denote the $m$-body part of the Hamiltonian in Eq.~\ref{eq:ab-initio}.
In the $m$-particle Hilbert space, taking into account the index (anti)symmetry of $v^{(m)}$ and the normalization of Fock states (including multiply occupied bosonic states), the matrix trace of $H^{(m)}$ is given in both statistics by
\begin{equation}
    \mathrm{Tr}_m\!\left(H^{(m)}\right) = m!\,\mathcal{T}^{(m)}.
\end{equation}
More generally, in an $n$-particle Hilbert space ($n \ge m$), each $m$-body diagonal contribution is weighted by the number of ways to distribute the remaining $n-m$ particles among the $M$ orbitals, giving
\begin{equation}
    \mathrm{Tr}_n\!\left(H^{(m)}\right) = c_{M,n,m}\, m!\, \mathcal{T}^{(m)},
    \label{eq:trace-n-body-m}
\end{equation}
where the combinatorial multiplicity factor is
\begin{equation}
    c_{M,n,m} =
    \begin{cases}
        \displaystyle\binom{M - m}{n - m}, & \text{fermions}, \\[10pt]
        \displaystyle\binom{M + n - 1}{n - m}, & \text{bosons}.
    \end{cases}
    \label{eq:multiplicity}
\end{equation}
Note that $c_{M,m,m} = 1$ in both cases.

We now proceed inductively by particle number.
Suppose that after a canonical transformation, the coefficients and their $m$-body traces are renormalized to their tilde versions.
At the one-particle level ($n=1$), no higher-order operator acts, so unitary trace conservation directly yields
\begin{equation}
    \sum_{i} \tilde{t}_{ii} = \sum_{i} t_{ii}.
    \label{eq:trace-1body}
\end{equation}
At the two-particle level ($n=2$), Eqs.~\ref{eq:trace-n-body-m} and~\ref{eq:multiplicity} give
\begin{equation}
    c_{M,2,1}\sum_{i} \tilde{t}_{ii} + 2!\sum_{ij} \tilde{v}_{ij;ij}^{(2)}
    = c_{M,2,1}\sum_{i} t_{ii} + 2!\sum_{ij} v_{ij;ij}^{(2)},
    \label{eq:trace-2p}
\end{equation}
where $c_{M,2,1} = M-1$ for fermions and $c_{M,2,1} = M+1$ for bosons.
Because of Eq.~\ref{eq:trace-1body}, it follows immediately that
\begin{equation}
    \sum_{ij} \tilde{v}_{ij;ij}^{(2)} = \sum_{ij} v_{ij;ij}^{(2)}.
    \label{eq:trace-2body}
\end{equation}
At the three-particle level ($n=3$), unitary trace conservation gives
\begin{align}
    &c_{M,3,1}\sum_{i}\tilde{t}_{ii}
    + 2!\,c_{M,3,2}\sum_{ij}\tilde{v}_{ij;ij}^{(2)}
    + 3!\sum_{ijk}\tilde{v}_{ijk;ijk}^{(3)} \nonumber \\
    &= c_{M,3,1}\sum_{i}t_{ii}
    + 2!\,c_{M,3,2}\sum_{ij}v_{ij;ij}^{(2)}
    + 3!\sum_{ijk}v_{ijk;ijk}^{(3)},
    \label{eq:trace-3p}
\end{align}
where $(c_{M,3,1}, c_{M,3,2}) = \left(\binom{M-1}{2},\, M-2\right)$ for fermions and $\left(\binom{M+2}{2},\, M+2\right)$ for bosons.
Using Eqs.~\ref{eq:trace-1body} and~\ref{eq:trace-2body}, we obtain
\begin{equation}
    \sum_{ijk} \tilde{v}_{ijk;ijk}^{(3)} = \sum_{ijk} v_{ijk;ijk}^{(3)}.
\end{equation}
By induction, $\tilde{\mathcal{T}}^{(n)} = \mathcal{T}^{(n)}$ holds for every $n$-body order $n = 1, \dots, N$ (with $n \le M$ for fermions).
}

\section{Commutation algorithm}
Here, we give a complete algorithm for computing a generic commutator by symbolic manipulation.
The general canonical commutation relations used are
\begin{subequations}
\begin{align}
[c_{i},c_{j}^{\dagger}]_{\eta} =&c_{i}c_{j}^{\dagger}-\eta c_{j}^{\dagger}c_{i}=\delta_{ij}; \label{eq:comm_ac}
\\
[c_{i}^{\dagger},c_{j}^{\dagger}]_{\eta} =&[c_{i},c_{j}]_{\eta}=0. \label{eq:comm_aa}
\end{align}
\end{subequations}

Using standard commutator decomposition rules, the commutator in Eq.~\ref{eq:genric-comm} can be separated into
\begin{widetext}
\begin{align}
\left[\prod_{i}c_{i}^{\dagger}\prod_{j}c_{j},\prod_{k}c_{k}^{\dagger}\prod_{l}c_{l}\right] =
-&\prod_{i}c_{i}^{\dagger}\left[ \prod_{k}c_{k}^{\dagger},\prod_{j}c_{j} \right]\prod_{l}c_{l}  +\prod_{k}c_{k}^{\dagger}\left[ \prod_{i}c_{i}^{\dagger}, \prod_{l}c_{l} \right]\prod_{j}c_{j} \nonumber \\
+& \prod_{k}c_{k}^{\dagger}\prod_{i}c_{i}^{\dagger}\left[ \prod_{j}c_{j}, \prod_{l}c_{l}\right]
- \left[\prod_{k}c_{k}^{\dagger},\prod_{i}c_{i}^{\dagger}\right] \prod_{j}c_{j} \prod_{l}c_{l}.
\label{eq:comm-decom}
\end{align}
Since we seek automatically generated normal-ordered results, we note that the last two terms are already in the desired order.
Specifically, for bosonic operators, these two terms are automatically zero, as follows from the basic bosonic commutation relation in Eq.~\ref{eq:comm_aa} with $\eta=1$. For fermionic operators, they are nonzero only if both operator strings contain an odd number of operators; in that case,
\begin{align}
    \left[ \prod_{j}c_{j}, \prod_{l}c_{l} \right] &= 2\prod_{j}c_{j}\prod_{l}c_{l}\\
    \left[\prod_{k}c_{k}^{\dagger},\prod_{i}c_{i}^{\dagger}\right] &= 2\prod_{k}c_{k}^{\dagger}\prod_{i}c_{i}^{\dagger}.
    \label{eq:aa}
\end{align}
The final contribution of these two terms is then determined up to a sign change due to the fermionic anticommutation relation when $\eta=-1$.

Next, we focus on the first two terms, from which all the nontrivial \rev{lower-order} terms stem.
As long as the commutator inside each term is normal ordered, the algorithms developed in the main text suffice.
The problem is then reduced to calculating Eq.~\ref{eq:ca_decompos}, as mentioned in the main text.
Because \rev{lower-order} terms arise from commuting two terms that share the same index, Eq.~\ref{eq:ca_decompos} can be further decomposed into four terms,
\begin{equation}
    [e^\dagger n^\dagger, n'e] = e^\dagger [n^\dagger, n']e -n'[e,e^\dagger]n^\dagger
    +n'e^\dagger[n^\dagger,e]
    -[n',e^\dagger]n^\dagger e
    \label{eq:ca-en}
\end{equation}
\end{widetext}
following the same decomposition rules.
Except for the second term, the other terms do not share any common index and, similarly to Eq.~\ref{eq:aa}, are nonzero only when both sides have an odd number of operators; they therefore occur only in the fermionic case.
If nonzero, all these terms require an additional sign correction in Eq.~\ref{eq:ca_decompos} when they are rearranged into a unique order. (Although the last two terms appear to require additional normal ordering, there is no index overlap, so one need only count the number of permutations before they can be uniquely defined.)
The only nontrivial part is then $[e^\dagger,e]$; with the help of Eqs.~\ref{eq:fermion-dc-equal-odd}, \ref{eq:fermion-dc-equal-even}, and \ref{eq:boson-dc-equal}, it can be evaluated directly.
Once Eq.~\ref{eq:ca-en} has been calculated and the signs have been corrected for the outermost operators in Eq.~\ref{eq:comm-decom}, the procedure is complete.

\section{Pseudospin operators}
As in many effective theories, the remaining degrees of freedom usually form a two- or three-level system.
Here, we show how the effective spin-1 operator in the low-pressure phase of nickelates is constructed from purely fermionic operators while preserving the necessary spin algebra.
The pseudospin-$1/2$ operator is defined as
\begin{equation}
    \mathbf{S}_{i}^{(1/2)}=\frac{1}{2}\sum_{\alpha\beta}c_{i\alpha}^{\dagger}\bm{\sigma}_{\alpha\beta}c_{i\beta},
\end{equation}
where the Greek letters represent eigenstates of the spin-$z$ component and $\bm{\sigma}$ denotes the Pauli matrices. The spin-1 states are formed from the two orbitals $d_{x^2-y^2}$ and $d_{3z^2-r^2}$ within one nickel atom.
In the triplet subspace, $t^{\dagger}_\alpha$ is defined as
\begin{equation}
    t^\dagger_1 \equiv X^\dagger_{\uparrow}Z^{\dagger}_{\uparrow},
    ~t^\dagger_2 \equiv \frac{1}{\sqrt{2}}(X^\dagger_{\uparrow}Z^{\dagger}_{\downarrow}+X^\dagger_{\downarrow}Z^{\dagger}_{\uparrow}),
    ~t^\dagger_3 \equiv X^\dagger_{\downarrow}Z^{\dagger}_{\downarrow}
\end{equation}
and the spin-1 operator is
\begin{equation}
    \mathbf{S}_i^{(1)}=\sum_{\alpha\beta}t_{i\alpha}^{\dagger}\mathbf{T}_{\alpha\beta}t_{i\beta},
\end{equation}
where $\mathbf{T}_{\alpha \beta}$ are spin-1 matrices acting on the triplet states.

One can verify this construction by first writing down the explicit fermionic version of the spin-1 operator using the underlying orbitals:
\begin{align} 
S^{z} & =n_{X\uparrow}n_{Z\uparrow}-n_{X\downarrow}n_{Z\downarrow}, \\ 
S^{+} & =X_{\uparrow}^{\dagger}Z_{\uparrow}^{\dagger}Z_{\downarrow}X_{\uparrow}+X_{\downarrow}^{\dagger}Z_{\uparrow}^{\dagger}Z_{\downarrow}X_{\downarrow}\nonumber \\  & +X_{\uparrow}^{\dagger}Z_{\uparrow}^{\dagger}Z_{\uparrow}X_{\downarrow}+X_{\uparrow}^{\dagger}Z_{\downarrow}^{\dagger}Z_{\downarrow}X_{\downarrow}, \\ 
S^{-} & =X_{\uparrow}^{\dagger}Z_{\downarrow}^{\dagger}Z_{\uparrow}X_{\uparrow}+X_{\downarrow}^{\dagger}Z_{\downarrow}^{\dagger}Z_{\uparrow}X_{\downarrow}\nonumber \\ & +X_{\downarrow}^{\dagger}Z_{\uparrow}^{\dagger}Z_{\uparrow}X_{\uparrow}+X_{\downarrow}^{\dagger}Z_{\downarrow}^{\dagger}Z_{\downarrow}X_{\uparrow}.
\label{eq:spin-one-operators} 
\end{align}
These definitions produce the expected action on the triplet states, \textit{e.g.},
\begin{equation}
    S^{+}\ket{1,-1}=S^{+}X_{\downarrow}^{\dagger}Z_{\downarrow}^{\dagger}\ket{0}=\sqrt{2}\ket{1,0},
\end{equation}
and
\begin{equation}
    S^{+}\ket{1,0}=S^{+}\frac{1}{\sqrt{2}}(X_{\uparrow}^{\dagger}Z_{\downarrow}^{\dagger}+X_{\downarrow}^{\dagger}Z_{\uparrow}^{\dagger})\ket{0}=\sqrt{2}\ket{1,1},
\end{equation}
which shows that $S^{+}$ properly satisfies the spin-raising algebra.

\bibliography{main}

\end{document}